\documentclass[11pt,a4paper]{article}
\usepackage[T1]{fontenc}
\usepackage{lmodern,amsmath,amssymb,amsthm,mathtools,booktabs,array,geometry,microtype}
\usepackage{cite}
\usepackage[hidelinks]{hyperref}
\hypersetup{pdftitle={Optimal List Sizes for Average-Radius List Decoding}}
\newtheorem{theorem}{Theorem}

\newtheorem{lemma}{Lemma}
\newtheorem{corollary}{Corollary}
\theoremstyle{definition}

\title{Optimal List Sizes for Average-Radius List-Decoding}
\author{Chenyang Zhang \thanks{C. Zhang is with the Research Center for Mathematics and Interdisciplinary Sciences, Shandong University, Qingdao 266237, China. Email: lxzcyang@163.com.}, Chong Shangguan\thanks{C. Shangguan is with the Research Center for Mathematics and Interdisciplinary Sciences, Shandong University, Qingdao 266237, China, and the Frontiers Science Center for Nonlinear Expectations, Ministry of Education, Qingdao 266237, China. Email: theoreming@163.com.}
}
\date{}
\begin{document}
\maketitle

\begin{abstract}
We determine the asymptotic order of the minimum list size required for $q$-ary average-radius list-decodable codes whose rates approach capacity. A code $C\subseteq\Sigma^n$ is $(p,L)$-average-radius list-decodable if, for every $y\in\Sigma^n$ and every $L+1$ distinct codewords $c_1,\ldots,c_{L+1}\in C$, their average Hamming distance from $y$ exceeds $pn$, that is, $\frac{1}{L+1}\sum_{i=1}^{L+1}d(c_i,y)>pn$. For every fixed $q\ge 2$ and $0<p<1-1/q$, we prove that there exists a constant $c_{q,p}>0$ such that, for every sufficiently small $\epsilon>0$ and all sufficiently large $n$, every $q$-ary $(p,L)$-average-radius list-decodable code of rate at least $1-h_q(p)-\epsilon$ satisfies $L\ge c_{q,p}/\epsilon$. This improves the $\Omega_p(1/\sqrt{\epsilon})$ lower bound of Guruswami and Narayanan for $q=2$ and strengthens the $\Omega_{q,p}(\log(1/\epsilon))$ lower bound inherited from ordinary list-decoding for every fixed $q>2$. Together with the known $O_{q,p}(1/\epsilon)$ upper bound from random coding [Guruswami and Narayanan, 2014], our result establishes that the minimum list size for arbitrary $q$-ary average-radius list-decodable codes of rate at least $1-h_q(p)-\epsilon$ is $\Theta_{q,p}(1/\epsilon)$. For every prime power $q$, the same lower bound, together with the $O_{q,p}(1/\epsilon)$ upper bound for random linear codes [Guruswami, Li, and Singhal, 2026], yields the same asymptotic order for linear codes over $\mathbb F_q$.
\end{abstract}

\section{Introduction}

List-decoding was introduced independently by Elias~\cite{Eli57} and Wozencraft~\cite{Woz58} as a relaxation of classical unique decoding. This relaxation allows the decoder to output a list of candidate codewords rather than a unique codeword. Decoding is considered successful as long as the transmitted codeword is included in the list. A central question is to determine the minimum list size required for list-decoding at a prescribed code rate and decoding radius. This question has been studied from both combinatorial and probabilistic perspectives, including lower bounds on the list size for arbitrary codes and random codes (see~\cite{GV05,Rud11,GN14,Eli91}). For further background, we refer the reader to the surveys of Guruswami~\cite{Gur06} and Guruswami and Rudra~\cite{GR09}.

Let $\Sigma$ be an alphabet of size $q\ge 2$. A nonempty code $C\subseteq\Sigma^n$ has rate $R(C)=n^{-1}\log_q|C|$. For a positive integer $n$, write $[n]=\{1,\ldots,n\}$. For $x,y\in\Sigma^n$, let $d(x,y)=|\{i\in[n]:x_i\ne y_i\}|$ denote the Hamming distance.

Let $0<p<1-1/q$ and let $L$ be a positive integer. A code $C\subseteq\Sigma^n$ is \emph{$(p,L)$-list-decodable} if for every $y\in\Sigma^n$ and every $L+1$ distinct codewords $c_1,\ldots,c_{L+1}\in C$, we have $\max_{i\in[L+1]}d(c_i,y)>pn$.
The \emph{list-decoding capacity} is the supremum of rates $R$ such that, for every $\epsilon>0$, one can choose a positive integer $L=L(q,p,\epsilon)$ so that every sufficiently large block length $n$ admits a $q$-ary $(p,L)$-list-decodable code of rate at least $R-\epsilon$. Zyablov and Pinsker~\cite{ZP81} and Elias~\cite{Eli91} proved that the list-decoding capacity is $1-h_q(p)$, where $h_q(p)=p\log_q(q-1)-p\log_q p-(1-p)\log_q(1-p)$ is the $q$-ary entropy function, with the convention $0\log_q 0=0$. 

For fixed $q\ge 2$ and $0<p<1-1/q$, let $L_{p,q}(\epsilon)$ denote the minimum positive integer $L$ such that every sufficiently large $n$ admits a $q$-ary $(p,L)$-list-decodable code of rate at least $1-h_q(p)-\epsilon$. For arbitrary codes, Blinovskii~\cite{Bli86} proved that $L_{p,2}(\epsilon)=\Omega_p(\log(1/\epsilon))$. Guruswami and Narayanan~\cite{GN14} gave a simpler proof that applies to every fixed alphabet, showing that $L_{p,q}(\epsilon)=\Omega_{q,p}(\log(1/\epsilon))$. On the other hand, random coding gives the upper bound $L_{p,q}(\epsilon)=O_{q,p}(1/\epsilon)$. Closing this gap for arbitrary codes remains open, even in the binary case~\cite{GV05}. Motivated by this gap, Guruswami and Narayanan~\cite{GN14} formalized and studied a stronger notion of list-decoding, which they called \emph{average-radius list-decoding}.

A code $C\subseteq\Sigma^n$ is \emph{$(p,L)$-average-radius list-decodable} if, for every $y\in\Sigma^n$ and every $L+1$ distinct codewords $c_1,\ldots,c_{L+1}\in C$, we have $\frac{1}{L+1}\sum_{i=1}^{L+1}d(c_i,y)>pn$. Clearly, every average-radius list-decodable code is also list-decodable, since the maximum distance is at least the average distance. However, the converse does not necessarily hold. Moreover, if a code is $(p,L)$-average-radius list-decodable, then it is also $(p,L')$-average-radius list-decodable for every $L'\ge L$. Average-radius list-decoding has been studied in several settings, including random linear codes~\cite{GLM22,GLS26}, Reed--Solomon codes over growing alphabets~\cite{BGM23,AGL24}, and folded Reed--Solomon and multiplicity codes~\cite{KRSW23,Tam24,CZ25}. It has also found applications and connections in compressed sensing~\cite{CGV13,GN14}.

The \emph{average-radius list-decoding capacity}, defined analogously, is also $1-h_q(p)$~\cite{ZP81,Eli91,GN14}. For fixed $q\ge 2$ and $0<p<1-1/q$, let $L^{\mathrm{avg}}_{p,q}(\epsilon)$ denote the minimum positive integer $L$ such that every sufficiently large $n$ admits a $q$-ary $(p,L)$-average-radius list-decodable code of rate at least $1-h_q(p)-\epsilon$. The lower bound for list-decodable codes also applies to average-radius list-decodable codes, since the latter are also list-decodable. Thus, $L^{\mathrm{avg}}_{p,q}(\epsilon)=\Omega_{q,p}(\log(1/\epsilon))$. For binary codes, Guruswami and Narayanan~\cite{GN14} proved the stronger lower bound $L^{\mathrm{avg}}_{p,2}(\epsilon)=\Omega_p(1/\sqrt{\epsilon})$. Random coding gives the upper bound $L^{\mathrm{avg}}_{p,q}(\epsilon)=O_{q,p}(1/\epsilon)$~\cite{GN14}. The same asymptotic upper bound is also achievable by random linear codes over every finite field~\cite{GLS26}. However, a gap remains between the known lower and upper bounds for arbitrary average-radius list-decodable codes. 

In this paper, we close this gap by proving that $L^{\mathrm{avg}}_{p,q}(\epsilon)=\Omega_{q,p}(1/\epsilon)$ for every fixed $q\ge 2$ and $0<p<1-1/q$. 

\subsection{Main results}
The following theorem establishes our main result for arbitrary average-radius list-decodable codes over every fixed alphabet.

\begin{theorem}\label{thm:lower}
Let $\Sigma$ be an alphabet of size $q\ge 2$ and let $0<p<1-1/q$. There exists a constant $c_{q,p}>0$ such that for every sufficiently small $\epsilon>0$ and all sufficiently large $n$, every $(p,L)$-average-radius list-decodable code $C\subseteq\Sigma^n$ of rate $R(C)\ge 1-h_q(p)-\epsilon$ satisfies $L\ge c_{q,p}/\epsilon$.
\end{theorem}

For $q=2$, Theorem~\ref{thm:lower} improves the lower bound of Guruswami and Narayanan~\cite{GN14} from $\Omega_p(1/\sqrt{\epsilon})$ to $\Omega_p(1/\epsilon)$. Combining Theorem~\ref{thm:lower} with the upper bounds for random codes~\cite{GN14} and random linear codes~\cite{GLM22,GLS26}, we obtain the following corollary.

\begin{corollary}\label{cor:opt}
Under the assumptions of Theorem~\ref{thm:lower}, we have $L^{\mathrm{avg}}_{p,q}(\epsilon)=\Theta_{q,p}(1/\epsilon)$. Moreover, if $q$ is a prime power, the same asymptotic bound holds when the codes are restricted to linear codes over $\mathbb F_q$.
\end{corollary}

Table~\ref{tab:results} summarizes the known upper and lower bounds on the list size for list-decoding and average-radius list-decoding. It covers arbitrary codes, random codes, and random linear codes. The bounds are stated as $\epsilon\to 0$, with $n$ taken sufficiently large for each fixed $\epsilon>0$.

\begin{table}[htbp]
\centering
\small
\setlength{\tabcolsep}{3pt}
\renewcommand{\arraystretch}{1.22}
\begin{tabular*}{\textwidth}{@{\extracolsep{\fill}}llccc@{}}
\toprule
& Code model & Upper bound & Previous lower bound & New lower bound\\
\midrule
List-decoding & Arbitrary binary & $O(1/\epsilon)$~\cite{ZP81} & $\Omega_p(\log(1/\epsilon))$~\cite{Bli86,GN14} & ---\\
& Arbitrary, $q>2$ & $O(1/\epsilon)$~\cite{ZP81} & $\Omega_{q,p}(\log(1/\epsilon))$~\cite{GN14} & ---\\
& Random & $O(1/\epsilon)$~\cite{ZP81} & $\Omega(1/\epsilon)$~\cite{LW21,KLT23} & ---\\
& Random linear & $O_{q,p}(1/\epsilon)$~\cite{GHK11} & $\Omega_{q,p}(1/\epsilon)$~\cite{GLM22} & ---\\
\midrule
\shortstack[l]{Average-radius\\list-decoding} & Arbitrary binary & $O(1/\epsilon)$~\cite{GN14} & $\Omega_p(1/\sqrt{\epsilon})$~\cite{GN14} & $\Omega_p(1/\epsilon)$ (Thm.~\ref{thm:lower})\\
& Arbitrary, $q>2$ & $O(1/\epsilon)$~\cite{GN14} & $\Omega_{q,p}(\log(1/\epsilon))$~\cite{GN14} & $\Omega_{q,p}(1/\epsilon)$ (Thm.~\ref{thm:lower})\\
& Random & $O(1/\epsilon)$~\cite{GN14} & $\Omega(1/\epsilon)$~\cite{LW21,KLT23} & ---\\
& Random linear & $O_{q,p}(1/\epsilon)$~\cite{GLS26,YZ26} & $\Omega_{q,p}(1/\epsilon)$~\cite{GLM22} & ---\\
\bottomrule
\end{tabular*}
\caption{List size bounds at rate $1-h_q(p)-\epsilon$ for fixed $q,p$. For arbitrary codes, upper bounds are existence results and lower bounds hold for every code. For random codes and random linear codes, the bounds hold with high probability as $n\to\infty$ for fixed $\epsilon>0$. For linear codes, $q$ is a prime power.}\label{tab:results}
\end{table}

\subsection{Proof overview}

\paragraph{From codewords to pairs of codewords.}
Guruswami and Narayanan~\cite{GN14} obtain a rate upper bound for binary $(p,L)$-average-radius list-decodable codes by reducing the problem to constant-weight codes. They first show that every binary $(p,L)$-average-radius list-decodable code $C$ contains a large subcode whose codewords all have the same Hamming distance from some word $x$. Translating $x$ to $0$ turns the subcode into a constant-weight code $S$. Since translations preserve Hamming distances, $S$ is also $(p,L)$-average-radius list-decodable. They then prove an upper bound on the size of any binary constant-weight $(p,L)$-average-radius list-decodable code. The key observation is that choosing a center $y$ close to one codeword $c^*$ allows $L$ other codewords to be farther from $y$ while keeping the average distance at most $pn$. More precisely, they show that if a binary constant-weight $(p,L)$-average-radius list-decodable code is too large, there must exist a center $y$ and $L+1$ distinct codewords $c^*,c_1,\ldots,c_L$, with $c^*$ close to $y$, such that their average distance from $y$ is at most $pn$. This contradicts the average-radius list-decoding condition. Combining the lower and upper bounds on $|S|$ gives a rate upper bound for the original code $C$, and hence $L^{\mathrm{avg}}_{p,2}(\epsilon)=\Omega_p(1/\sqrt{\epsilon})$.

We use the same observation about average distance, We sample a constant-weight subset by applying a uniformly random Hamming isometry to $C$. Fix a symbol $0\in\Sigma$ and let $\Omega_w$ denote the set of words in $\Sigma^n$ with exactly $w$ nonzero coordinates. Choose a Hamming isometry $\varphi$ of $\Sigma^n$ uniformly at random and define $S=\varphi(C)\cap\Omega_w$. Since Hamming isometries preserve the average-radius list-decoding property and the property is inherited by subsets, $S$ also satisfies the $(p,L)$-average-radius list-decoding condition whenever $C$ does. Moreover, each fixed codeword is mapped uniformly over $\Sigma^n$, so $\mathbb E|S|=|C||\Omega_w|/q^n$. Thus, an upper bound on $\mathbb E|S|$ gives an upper bound on $|C|$.

Our main idea is to bound $\mathbb E|S|$ through its second moment. By the Cauchy--Schwarz inequality, $(\mathbb E|S|)^2\le\mathbb E|S|^2$. Expanding $|S|^2$ and taking expectation give a sum over ordered pairs of codewords in $S$. A uniformly random Hamming isometry maps each ordered pair uniformly to the set of ordered pairs at the same distance. Thus, the second-moment estimate reduces to counting ordered pairs of codewords in $S$ at each Hamming distance. The difficulty is that we can obtain useful density bounds only for a certain range of distances.

\paragraph{Short and intermediate distances.}
Fix $x\in C$ and let $d_1=\lfloor(p+\gamma/L)n\rfloor$, where $\gamma>0$ is a constant. If $d(x,z)\le(p-\gamma)n$, then at most $L-1$ other codewords can be within distance $d_1$ of $z$. The saving of $\gamma n$ for $x$ allows an additional distance of $\gamma n/L$ for each of the other codewords. Taking $z=x$ bounds the number of pairs at distance at most $d_1$.

For each distance $j$ in the intermediate range $d_1<j\le d_2$, we bound the number of codewords at distance $j$ from a fixed codeword $x\in C$. Equivalently, we seek an upper bound on $|C\cap\Omega_j(x)|/|\Omega_j|$. By the average-radius condition, any ball of radius $d_1$ centered at $z$ with $d(x,z)\le(p-\gamma)n$ contains at most $L-1$ codewords other than $x$. Thus, it suffices to find a center $z$ for which the sphere $\Omega_{d_1}(z)$ has a large intersection with $\Omega_j(x)$. We construct $z$ by starting from $x$ and moving the center one coordinate at a time until its distance from $x$ is $\lfloor(p-\gamma)n\rfloor$. We choose a word $y$ uniformly at random from $\Omega_{d_1}(x)$ and apply to it the same coordinate changes. The average-distance estimate shows that a constant fraction of the initial choices of $y$ result in a final transformed word at distance at least $j$ from $x$. Since each such word starts at distance $d_1<j$ from $x$ and its distance from $x$ changes by at most one at each step, it must reach distance $j$ at some intermediate step. Averaging over the steps yields a center $z$ for which $\Omega_{d_1}(z)\cap\Omega_j(x)$ is large. A further averaging over the Hamming isometries fixing $x$ gives an upper bound on the density of codewords in $\Omega_j(x)$. Combining this density bound with the size of spheres at radius $d_1$ yields the improved rate bound.

\paragraph{Long distances.}
Let $\bar d$ be the average distance between two independent uniform words of $\Omega_w$. The average distance in any nonempty subset of $\Omega_w$ is at most $\bar d$. Hence $\sum_{x,y\in S}(\bar d-d(x,y))\ge 0$. However, the range of intermediate distances ends strictly below $\bar d$. Pairs with distances between $d_2$ and $\bar d$ contribute positively to this sum, but their number is not controlled by the preceding estimates.

To control the contribution from pairs at large distances, we consider higher powers of the differences. Since $\bar d-d(x,y)$ can be expressed as an inner product, the sum of its $s$-th powers over $S^2$ is nonnegative for every positive integer $s$. The even power gives a lower bound proportional to $|S|^2$. However, the even power alone does not suffice, since pairs at large distances can also make large positive contributions to the sum. This allows us to control the contribution from pairs at large distances and obtain a lower bound on $|S|^2$ using only pairs at short and intermediate distances.

\section{Preliminaries}\label{sec:prelim}

Throughout the paper, $q\ge 2$ and $0<p<1-1/q$ are fixed. We use $\log$ for the logarithm to base $q$. The constants in $O(\cdot)$, $\Omega(\cdot)$ and $\Theta(\cdot)$ may depend on $q$ and $p$. Any additional dependence is stated explicitly.

Fix a symbol $0\in\Sigma$. For $x\in\Sigma^n$ and an integer $0\le j\le n$, let $B_j(x)=\{y\in\Sigma^n:d(x,y)\le j\}$ and $\Omega_j(x)=\{y\in\Sigma^n:d(x,y)=j\}$ denote the Hamming ball and sphere of radius $j$ centered at $x$, respectively. In particular, write $\Omega_j=\Omega_j(0^n)$. Clearly,
$$|\Omega_j(x)|=\binom{n}{j}(q-1)^j,\qquad |B_j(x)|=\sum_{i=0}^j\binom{n}{i}(q-1)^i.$$

By Stirling's formula, for $0\le j\le n$, we have $|\Omega_j|=q^{nh_q(j/n)+O(\log n)}$. More precisely, uniformly for $j/n$ in any fixed closed subinterval of $(0,1)$,
\begin{equation}\label{eq:sphere}
|\Omega_j|=\Theta\left(\frac{q^{nh_q(j/n)}}{\sqrt{n}}\right).
\end{equation}
Moreover, for $0\le j\le (1-1/q)n$, we have
\begin{equation}\label{eq:ball}
|B_j(x)|\le q^{nh_q(j/n)}.
\end{equation}

A Hamming isometry is a bijection $\varphi:\Sigma^n\to\Sigma^n$ satisfying $d(\varphi(x),\varphi(y))=d(x,y)$ for all $x,y\in\Sigma^n$. We use the group of Hamming isometries obtained by composing coordinate permutations with independent alphabet permutations in each coordinate. More precisely, its elements have the form 
$$\varphi(x_1,\ldots,x_n)=(\pi_1(x_{\sigma(1)}),\ldots,\pi_n(x_{\sigma(n)})),$$
where $\sigma$ is a permutation of $[n]$ and $\pi_i$ is a permutation of $\Sigma$ for each $i\in[n]$. These representations are unique, so the group has order $n!(q!)^n$. Throughout, random Hamming isometries are sampled from this group.

The following lemma gives three properties of Hamming isometries that will be used in our proof.
\begin{lemma}\label{lem:isometry}
Let $\varphi$ be a uniformly random Hamming isometry of $\Sigma^n$. Then the following statements hold.
\begin{enumerate}
    \item[(1)] If $C\subseteq\Sigma^n$ is a $(p,L)$-average-radius list-decodable code, then $\varphi(C)$ is also a $(p,L)$-average-radius list-decodable code.
    \item[(2)] For any $x,u\in\Sigma^n$,
    $$\Pr_\varphi[\varphi(x)=u]=\frac{1}{q^n}.$$
    \item[(3)] For any $x,y,u,v\in\Sigma^n$ with $d(x,y)=d(u,v)=j$,
    $$\Pr_\varphi[\varphi(x)=u,\ \varphi(y)=v]=\frac{1}{q^n\binom{n}{j}(q-1)^j}.$$
\end{enumerate}
\end{lemma}

\begin{proof}
We first prove $(1)$. Let $y_1,\ldots,y_{L+1}$ be distinct codewords in $\varphi(C)$. As $\varphi$ is a bijection, $\varphi^{-1}(y_1),\ldots,\varphi^{-1}(y_{L+1})$ are distinct codewords in $C$. Recall that $\varphi$ preserves Hamming distances and $C$ is $(p,L)$-average-radius list-decodable. Then for any $z\in\Sigma^n$, we have
$$\sum_{i=1}^{L+1}d(y_i,z)=\sum_{i=1}^{L+1}d(\varphi^{-1}(y_i),\varphi^{-1}(z))
>(L+1)pn.$$
Therefore, $\varphi(C)$ is a $(p,L)$-average-radius list-decodable code.

We next prove (2). Fix $x,u\in\Sigma^n$. For each of the $n!$ choices of $\sigma$, the condition $\varphi(x)=u$ is equivalent to $\pi_i(x_{\sigma(i)})=u_i$ for all $i\in[n]$. Thus there are $(q-1)!$ choices for each $\pi_i$. It follows that
$$\Pr_\varphi[\varphi(x)=u]=\frac{n!((q-1)!)^n}{n!(q!)^n}=\frac{1}{q^n}.$$

Finally, we prove (3). Fix $x,y,u,v\in\Sigma^n$ with $d(x,y)=d(u,v)=j$. To satisfy $\varphi(x)=u$ and $\varphi(y)=v$, the coordinate permutation $\sigma$ must satisfy $x_{\sigma(i)}=y_{\sigma(i)}$ if and only if $u_i=v_i$. There are $j!(n-j)!$ such permutations. For each choice of $\sigma$, the alphabet permutation $\pi_i$ must satisfy $\pi_i(x_{\sigma(i)})=u_i$ and $\pi_i(y_{\sigma(i)})=v_i$.
If $u_i=v_i$, there are $(q-1)!$ choices for $\pi_i$. Otherwise, there are $(q-2)!$ choices. Therefore,
$$\Pr_\varphi[\varphi(x)=u,\varphi(y)=v]=\frac{j!(n-j)!((q-2)!)^j((q-1)!)^{n-j}}{n!(q!)^n}=\frac{1}{q^n\binom{n}{j}(q-1)^j}.$$
This completes the proof.
\end{proof}

Conditioning a uniformly random $\varphi$ on $\varphi(x)=x$ gives a uniform isometry fixing $x$. By parts \textup{(2)} and \textup{(3)} of Lemma~\ref{lem:isometry}, for every $y\in\Omega_j(x)$ the conditional distribution of $\varphi(y)$ is uniform on $\Omega_j(x)$.

Let $X,Y$ be independent uniform random words in $\Omega_w$, and set $a=w/n$. For each coordinate, the probability that $X$ and $Y$ agree is $(1-a)^2+a^2/(q-1)$. By linearity of expectation, the average Hamming distance over all ordered pairs in $\Omega_w^2$ is
$$\bar d:=\frac{1}{|\Omega_w|^2}\sum_{x,y\in\Omega_w}d(x,y)=\mathbb{E}[d(X,Y)]=n\left(2a-\frac{qa^2}{q-1}\right)=nf(a),$$
where $f(a)=2a-\frac{qa^2}{q-1}$ for $0\le a\le 1$. Note that $f(p)-p=p\left(1-\frac{qp}{q-1}\right)>0$ for $0<p<1-1/q$.

\section{Proof of Theorem~\ref{thm:lower}}\label{sec:local}
Let $C\subseteq\Sigma^n$ be a nonempty $(p,L)$-average-radius list-decodable code. Choose a sufficiently small constant $t>0$, depending only on $q$ and $p$, and set
$$\gamma=\frac{t}{4},\qquad
d_1=\left\lfloor\left(p+\frac{\gamma}{L}\right)n\right\rfloor,\qquad
d_2=(f(p)-t)n,\qquad
w=\lfloor(p+t)n\rfloor.$$
Since $f(p)>p$ and $0<p<1-1/q$, we may choose $t$ small enough so that $\gamma<p$, $p+\gamma<f(p)-t$, and $p+t<1-1/q$. Since $L\geq 1$, these conditions imply $d_1<d_2$. Moreover, for sufficiently large $n$, we have $d_1\geq pn-1\geq(p-\gamma)n$. Throughout this proof, we assume that $n$ is sufficiently large.

Choose a uniformly random Hamming isometry $\varphi$ of $\Sigma^n$ and let $S=\varphi(C)\cap\Omega_w$. By Lemma~\ref{lem:isometry}\textup{(2)}, we have
\begin{equation}\label{eq:first}
\mathbb E|S|=\frac{|C||\Omega_w|}{q^n}.
\end{equation}
To estimate $\mathbb E|S|^2$, we partition the ordered pairs in $S^2$ into three classes according to their distances: $d(u,v)\le d_1$, $d_1<d(u,v)\le d_2$, and $d(u,v)>d_2$. The first class includes the diagonal pairs.

\subsection{Short and intermediate distances}\label{subsec:short}
By the average-radius condition, for every $x\in C$ and every $z\in\Sigma^n$ with $d(x,z)\le (p-\gamma)n$, we have
\begin{equation}\label{eq:local}
|C\cap B_{d_1}(z)|\le L.
\end{equation}
Note that $x\in B_{d_1}(z)$. If there exist $L$ other codewords $c_1,\ldots,c_L$ in $B_{d_1}(z)$, then
$$d(x,z)+\sum_{i=1}^L d(c_i,z)\le (p-\gamma)n+L\left(p+\frac{\gamma}{L}\right)n=(L+1)pn,$$
contradicting the average-radius condition. In particular, each $x\in C$ has at most $L-1$ other codewords within distance $d_1$. By Lemma~\ref{lem:isometry}\textup{(1)}, the same holds for $\varphi(C)$. Including the diagonal pairs, we obtain
\begin{equation}\label{eq:short}
|\{(u,v)\in S^2:d(u,v)\le d_1\}|\le L|S|.
\end{equation}

For intermediate distances, we first bound the proportion of codewords in $\Omega_j(x)$ for each $x\in C$ and $d_1<j\le d_2$. To this end, we construct a center $z\in\Sigma^n$ with $d(x,z)\le(p-\gamma)n$ such that $|\Omega_j(x)\cap\Omega_{d_1}(z)|$ is large. Since $\Omega_{d_1}(z)\subseteq B_{d_1}(z)$, this intersection contains at most $L-1$ codewords. Averaging over the Hamming isometries fixing $x$ then gives the desired bound.

\begin{lemma}\label{lem:intermediate}
Let $u,v\in\Omega_w$ with $d_1<d(u,v)\le d_2$. Then, for sufficiently large $n$,
\begin{equation*}
\Pr[u,v\in S]\le\frac{\mathbb E|S|}{|\Omega_w|}\frac{2(n+1)L}{t|\Omega_{d_1}|}.
\end{equation*}
\end{lemma}

\begin{proof}
Let $j=d(u,v)$. Recall that $S=\varphi(C)\cap\Omega_w$, where $\varphi$ is a uniformly random Hamming isometry. By Lemma~\ref{lem:isometry}, we have
\begin{align*}
\Pr[u,v\in S]
&=\sum_{\substack{x,y\in C\\d(x,y)=j}}\Pr[\varphi(x)=u,\varphi(y)=v]\\
&=|\{(x,y)\in C^2:d(x,y)=j\}|\cdot\frac{1}{q^n\binom{n}{j}(q-1)^j}\\
&=\sum_{x\in C}|\{y\in C:d(x,y)=j\}|\cdot\frac{1}{q^n|\Omega_j|}\\
&=\frac{1}{q^n}\sum_{x\in C}\frac{|C\cap\Omega_j(x)|}{|\Omega_j|}.
\end{align*}
Since $\mathbb E|S|=|C||\Omega_w|/q^n$, it suffices to show that for every $x\in C$,
\begin{equation}\label{eq:sphere-density}
\frac{|C\cap\Omega_j(x)|}{|\Omega_j|}\le\frac{2(n+1)(L-1)}{t|\Omega_{d_1}|}.
\end{equation}

Fix $x\in C$. By the average-radius condition, for any $z\in\Sigma^n$ with $d(x,z)\le(p-\gamma)n$, the intersection $\Omega_j(x)\cap\Omega_{d_1}(z)$ contains at most $L-1$ codewords. Choose $\psi$ uniformly at random from the Hamming isometries fixing $x$. Then $\psi(\Omega_j(x)\cap\Omega_{d_1}(z))=\Omega_j(x)\cap\Omega_{d_1}(\psi(z))$ and $d(x,\psi(z))=d(x,z)\le(p-\gamma)n$. Thus, $|C\cap\psi(\Omega_j(x)\cap\Omega_{d_1}(z))|\le L-1$. By Lemma~\ref{lem:isometry}, we have
\begin{align*}
L-1&\ge\mathbb E_\psi|C\cap\psi(\Omega_j(x)\cap\Omega_{d_1}(z))|\\
&=\sum_{y\in\Omega_j(x)\cap\Omega_{d_1}(z)}\Pr_\psi[\psi(y)\in C]\\
&=|\Omega_j(x)\cap\Omega_{d_1}(z)|\frac{|C\cap\Omega_j(x)|}{|\Omega_j|}.
\end{align*}
We therefore seek a center $z\in\Sigma^n$ with $d(x,z)\le(p-\gamma)n$ such that
\begin{equation}\label{eq:sphere-intersection}
|\Omega_j(x)\cap\Omega_{d_1}(z)|\ge\frac{t}{2(n+1)}|\Omega_{d_1}|.
\end{equation}

Let $d_0=\lfloor(p-\gamma)n\rfloor$. For each of the first $d_0$ coordinates, fix a permutation of $\Sigma$ that changes the corresponding symbol of $x$. For an integer $0\le s\le d_0$, let $\varphi_s$ be the Hamming isometry obtained by applying the chosen permutations to the first $s$ coordinates and leaving the remaining coordinates unchanged. Let $z_s=\varphi_s(x)$. Then $d(x,z_s)=s$.
Choose $y$ uniformly at random from $\Omega_{d_1}(x)$ and let $y^{(s)}=\varphi_s(y)$. Then $y^{(s)}$ is uniform on $\Omega_{d_1}(z_s)$. Moreover, $d(x,y^{(0)})=d_1$ and $|d(x,y^{(s)})-d(x,y^{(s-1)})|\le 1$ for every $s\in[d_0]$. Since $d_1<j$, the distance must equal $j$ at some step if $d(x,y^{(d_0)})\ge j$. Therefore,
\begin{equation}\label{eq:cross}
\sum_{s=0}^{d_0}\frac{|\Omega_j(x)\cap\Omega_{d_1}(z_s)|}{|\Omega_{d_1}|}=\sum_{s=0}^{d_0}\Pr[d(x,y^{(s)})=j]\ge\Pr[d(x,y^{(d_0)})\ge j].
\end{equation}

For $i>d_0$, the symbol $y_i$ remains unchanged, so $\Pr[y_i^{(d_0)}\neq x_i]=d_1/n$. For $i\le d_0$, the chosen permutation changes $x_i$ and maps one of the other $q-1$ symbols to $x_i$. Since $y$ is uniform on $\Omega_{d_1}(x)$, each symbol different from $x_i$ occurs in coordinate $i$ with probability $d_1/((q-1)n)$. Hence, $\Pr[y_i^{(d_0)}\neq x_i]=1-d_1/((q-1)n)$. It follows that
\begin{align*}
\mathbb E d(x,y^{(d_0)})
&=\sum_{i=1}^n\Pr[y_i^{(d_0)}\neq x_i]=d_1\left(1-\frac{qd_0}{(q-1)n}\right)+d_0\\
&\ge pn+d_0\left(1-\frac{qp}{q-1}\right)-1\\
&\ge nf(p)-\gamma n-2\\
&\ge d_2+\frac{tn}{2}
\end{align*}
where the first inequality uses $d_1\ge pn-1$ and $0\le 1-qd_0/((q-1)n)\le 1$, and the second follows from $d_0\ge(p-\gamma)n-1$ and $0<1-qp/(q-1)<1$.

On the other hand, we have
\begin{equation*}
\mathbb E d(x,y^{(d_0)})\le j\Pr[d(x,y^{(d_0)})<j]+n\Pr[d(x,y^{(d_0)})\ge j]\le j+n\Pr[d(x,y^{(d_0)})\ge j].
\end{equation*}
Combining the above inequalities with $j\le d_2$, we obtain $\Pr[d(x,y^{(d_0)})\ge j]\ge t/2$. By~\eqref{eq:cross}, there exists an integer $0\le s\le d_0$ such that
\begin{equation*}
|\Omega_j(x)\cap\Omega_{d_1}(z_s)|\ge\frac{t}{2(d_0+1)}|\Omega_{d_1}|\ge\frac{t}{2(n+1)}|\Omega_{d_1}|.
\end{equation*}
Since $d(x,z_s)=s\le(p-\gamma)n$, taking $z=z_s$ establishes~\eqref{eq:sphere-intersection} and hence~\eqref{eq:sphere-density}. This completes the proof.
\end{proof}

\subsection{Long distances}\label{subsec:long}
Recall that $\bar d=nf(w/n)$ is the average distance over all ordered pairs in $\Omega_w^2$, including the diagonal. Let $\{e_a:a\in\Sigma\}$ be the standard basis of $\mathbb R^q$, and let $\mu$ be the distribution of a coordinate of a uniformly random word in $\Omega_w$. Thus $\mu(0)=1-w/n$ and $\mu(a)=w/((q-1)n)$ for $a\ne 0$. The computation in Section~\ref{sec:prelim} gives $\bar d=n(1-\|\mu\|^2)$. Every $x\in\Omega_w$ has exactly $w$ nonzero coordinates, so $\sum_{i=1}^n\langle e_{x_i},\mu\rangle=(n-w)(1-w/n)+w^2/((q-1)n)=n\|\mu\|^2$. Hence for $x,y\in\Omega_w$,
\begin{align*}
\bar d-d(x,y)&=n-d(x,y)-n\|\mu\|^2=\sum_{i=1}^n\langle e_{x_i},e_{y_i}\rangle-n\|\mu\|^2=\sum_{i=1}^n\langle e_{x_i}-\mu,e_{y_i}-\mu\rangle.
\end{align*}
We identify $(\mathbb R^q)^n$ with $\mathbb R^{qn}$ and define $\xi_x=(e_{x_i}-\mu)_{i=1}^n\in\mathbb R^{qn}$ for each $x\in\Omega_w$. Then
\begin{equation}\label{eq:inner}
\bar d-d(x,y)=\langle\xi_x,\xi_y\rangle.
\end{equation}
In particular, $\|\xi_x\|^2=\bar d$. Thus,
\begin{equation*}
\sum_{x,y\in S}(\bar d-d(x,y))=\sum_{x,y\in S}\langle\xi_x,\xi_y\rangle=\left\langle\sum_{x\in S}\xi_x,\sum_{y\in S}\xi_y\right\rangle=\left\|\sum_{x\in S}\xi_x\right\|^2\ge 0.
\end{equation*}
This implies that the average distance over all ordered pairs in $S^2$ is at most $\bar d$ whenever $S$ is nonempty. More generally, for any positive integer $s$, the definition of the inner product on $(\mathbb{R}^{qn})^{\otimes s}$ gives $\langle\xi_x^{\otimes s},\xi_y^{\otimes s}\rangle=\langle\xi_x,\xi_y\rangle^s$. Therefore,
\begin{equation}\label{eq:powers}
\sum_{x,y\in S}(\bar d-d(x,y))^s=\sum_{x,y\in S}\langle\xi_x^{\otimes s},\xi_y^{\otimes s}\rangle=\left\|\sum_{x\in S}\xi_x^{\otimes s}\right\|^2\ge 0.
\end{equation}

The estimate of Lemma~\ref{lem:intermediate} covers distances up to $d_2$. We control the remaining pairs by taking high powers of $\bar d-d(x,y)$. Note that $p\le w/n\le p+t$ for sufficiently large $n$. Since $0<f'(a)=2-2qa/(q-1)\le 2$ for $a\in[p,p+t]$,
\begin{equation}\label{eq:cutoff}
0<\bar d-d_2=n\left(f(w/n)-f(p)+t\right)\le 3tn.
\end{equation}

For a positive integer $m$, define
$$Z_{xy}=\frac{\bar d-d(x,y)}{4tn},\qquad M_{xy}=Z_{xy}^{2m},\qquad \overline M=\frac{1}{|\Omega_w|^2}\sum_{x,y\in\Omega_w}M_{xy}.$$
The matrix $\mathbf M=(M_{xy})_{x,y\in\Omega_w}$ is the Gram matrix of the vectors $(\xi_x/\sqrt{4tn})^{\otimes 2m}$ by~\eqref{eq:inner}, so it is positive semidefinite (see~\cite{HJ13}). Write $M_0=(\bar d/(4tn))^{2m}$ for its common diagonal entry. By the Cauchy--Schwarz inequality and $\|\xi_x\|^2=\bar d$, we have $0\le M_{xy}\le M_0$ for all $x,y\in\Omega_w$. By~\eqref{eq:cutoff}, any pair with $d(x,y)>d_2$ satisfies $Z_{xy}<3/4$.

\begin{lemma}\label{lem:weight}
If $\overline M\ge 4$, then for every $S\subseteq\Omega_w$,
\begin{equation*}
\sum_{\substack{x,y\in S\\d(x,y)\le d_2}}M_{xy}\ge \frac{\overline M}{2(1+1/(4t))}|S|^2.
\end{equation*}
\end{lemma}

\begin{proof}
We first show that
\begin{equation}\label{eq:even}
\sum_{x,y\in S}M_{xy}\ge\overline M|S|^2.
\end{equation}
The Hamming isometries fixing $0^n$ act transitively on $\Omega_w$. Since $M_{xy}$ depends only on $d(x,y)$, all row sums of $\mathbf M$ equal $|\Omega_w|\overline M$. Hence $\mathbf M\mathbf 1=|\Omega_w|\overline M\mathbf 1$, where $\mathbf 1$ is the all-ones vector. If $\mathbf 1_S$ denotes the indicator vector of $S$, then
\begin{align*}
\sum_{x,y\in S}(M_{xy}-\overline M)&=\mathbf 1_S^T\mathbf M\mathbf 1_S-\overline M|S|^2=\mathbf 1_S^T\mathbf M\mathbf 1_S-\left(\frac{|S|}{|\Omega_w|}\right)^2\mathbf 1^T\mathbf M\mathbf 1\\
&=\left(\mathbf 1_S-\frac{|S|}{|\Omega_w|}\mathbf 1\right)^T\mathbf M\left(\mathbf 1_S-\frac{|S|}{|\Omega_w|}\mathbf 1\right)\\
&\ge 0,
\end{align*}
This proves~\eqref{eq:even}.

We next use~\eqref{eq:powers} to control pairs at larger distances. Applying~\eqref{eq:powers} with $s=2m+1$, we have $\sum_{x,y\in S}Z_{xy}^{2m+1}\ge 0$. Combining this with~\eqref{eq:even}, we obtain
\begin{equation}\label{eq:poly}
\sum_{x,y\in S}M_{xy}(1+Z_{xy})=\sum_{x,y\in S}M_{xy}+\sum_{x,y\in S}Z_{xy}^{2m+1}\ge\overline M|S|^2.
\end{equation}

For $d(x,y)>d_2$, we have $Z_{xy}<3/4$. If $Z_{xy}<-1$, then $M_{xy}(1+Z_{xy})\le 0$. Otherwise, $|Z_{xy}|\le 1$ and hence $M_{xy}(1+Z_{xy})\le 2$. Therefore,
\begin{equation*}
\sum_{\substack{x,y\in S\\d(x,y)>d_2}}M_{xy}(1+Z_{xy})\le 2|S|^2.
\end{equation*}
On the other hand, $\bar d\le n$ gives $Z_{xy}\le 1/(4t)$ for all $x,y\in\Omega_w$. Thus, 
\begin{align*}
\left(1+\frac{1}{4t}\right)\sum_{\substack{x,y\in S\\d(x,y)\le d_2}}M_{xy}&\ge\sum_{\substack{x,y\in S\\d(x,y)\le d_2}}M_{xy}(1+Z_{xy})\\
&=\sum_{\substack{x,y\in S}}M_{xy}(1+Z_{xy})-\sum_{\substack{x,y\in S\\d(x,y)> d_2}}M_{xy}(1+Z_{xy})\\
&\ge (\overline M-2)|S|^2\ge\frac{\overline M}{2}|S|^2,
\end{align*}
where the last inequality follows from the assumption that $\overline M\ge 4$. This completes the proof.
\end{proof}

This use of a positive semidefinite matrix with entries depending only on distance is related to Delsarte's linear programming method~\cite{Del73}. The following lemma gives a lower bound on $\overline M$, obtained by applying the higher-order Welch bound~\cite{Wel74, DHC12}.

\begin{lemma}\label{lem:moment}~\cite[Theorem 2.3]{DHC12}
With the notation above, for every positive integer $m$, $\overline M\ge M_0\binom{qn+m-1}{m}^{-1}$.
\end{lemma}

Using $\binom{qn+m-1}{m}\le(e(qn+m)/m)^m$ and the definition of $M_0$, we obtain
\begin{equation}\label{eq:moment}
\overline M\ge M_0\binom{qn+m-1}{m}^{-1}\ge\left(\frac{\bar d^2m}{16et^2n^2(qn+m)}\right)^m.
\end{equation}

\subsection{Completion of the proof}\label{subsec:complete}
By taking $t$ sufficiently small, we may further assume that
\begin{equation}\label{eq:tconditions}
\frac{f(p)^2}{32e(q+1)\sqrt{t}}\geq 2,\qquad 2\sqrt{t}\log(1/t)\leq\frac14h_q'(p),\qquad h_q'(p+t)\geq\frac34h_q'(p).
\end{equation}
These conditions are compatible with the earlier restrictions on $t$. Indeed, the left-hand sides of the first two inequalities tend to infinity and zero, respectively, as $t\to0^+$. The third follows from the continuity of $h_q'$ at $p$.
\begin{proof}[Proof of Theorem~\ref{thm:lower}]
Take $m=\lfloor t^{3/2}n\rfloor$. For sufficiently large $n$, we have $2\le m\le n$ and $m\ge t^{3/2}n/2$. Recall that $p\le w/n\le p+t$ and $\bar d=nf(w/n)\ge nf(p)$. By~\eqref{eq:moment} and \eqref{eq:tconditions}, we have
\begin{align*}
\overline M
&\ge\left(\frac{\bar d^2m}{16et^2n^2(qn+m)}\right)^m\ge\left(\frac{f(p)^2}{16e(q+1)}\frac{m}{t^2n}\right)^m\ge\left(\frac{f(p)^2}{32e(q+1)\sqrt{t}}\right)^m\ge 2^m\ge 4,
\end{align*}

We next show that 
\begin{equation}\label{eq:M_0}
    \frac{M_0}{\overline M}\le\frac{|\Omega_w|}{|\Omega_{d_1}|}.
\end{equation}
Since $\overline M\ge4$, it suffices to prove the stronger bound $M_0\le|\Omega_w|/|\Omega_{d_1}|$. On the one hand, since $\bar d\leq n$ and $m\leq t^{3/2}n$, our choice of $t$ gives
\begin{align*}
\log M_0\le 2m\log(1/(4t))\le 2t^{3/2}n\log(1/t)\le \frac{1}{4}h'_q(p)tn.
\end{align*}
On the other hand, for sufficiently large $n$, both $d_1/n$ and $w/n$ lie in $[p/2,p+t]$. On this interval, $h_q'$ is bounded and $h_q$ is increasing. Applying~\eqref{eq:sphere}, we obtain
\begin{align*}
\log|\Omega_{d_1}|&=nh_q(p+\gamma/L)-\tfrac12\log n+O_{q,p}(1),\\
\log\frac{|\Omega_w|}{|\Omega_{d_1}|}&\ge n\big(h_q(p+t)-h_q(p+t/4)\big)-O_{q,p}(1).
\end{align*}
By the concavity of $h_q$ and~\eqref{eq:tconditions},
$$h_q(p+t)-h_q(p+t/4)\ge \tfrac34 t h_q'(p+t)\ge \tfrac9{16}t h_q'(p).$$
Since $h_q'(p)>0$, for sufficiently large $n$ we obtain $\log\frac{|\Omega_w|}{|\Omega_{d_1}|}\ge \frac12 h_q'(p)tn\ge\log M_0$, as desired.

We now apply Lemma~\ref{lem:weight} to bound $|C|$. By the Cauchy--Schwarz inequality, we have
\begin{align*}
    \frac{\overline M}{2(1+1/(4t))}(\mathbb E|S|)^2
    &\le\frac{\overline M}{2(1+1/(4t))}\mathbb E|S|^2\le\mathbb E\sum_{\substack{x,y\in S\\d(x,y)\le d_2}}M_{xy}\\
    &=\mathbb E\sum_{\substack{x,y\in S\\d(x,y)\le d_1}}M_{xy}+\mathbb E\sum_{\substack{x,y\in S\\d_1<d(x,y)\le d_2}}M_{xy}\\
    &\le LM_0\mathbb E|S|+\mathbb E\sum_{\substack{x,y\in S\\d_1<d(x,y)\le d_2}}M_{xy},
\end{align*}
where the last inequality follows from~\eqref{eq:short}. It remains to bound the contribution from pairs $(x,y)$ with $d_1<d(x,y)\le d_2$. By Lemma~\ref{lem:intermediate},
\begin{align*}
\mathbb E\sum_{\substack{x,y\in S\\d_1<d(x,y)\le d_2}}M_{xy}
&=\sum_{\substack{x,y\in\Omega_w\\d_1<d(x,y)\le d_2}}M_{xy}\Pr[x,y\in S]\\
&\le\frac{\mathbb E|S|}{|\Omega_w|}\frac{2(n+1)L}{t|\Omega_{d_1}|}\sum_{x,y\in\Omega_w}M_{xy}
=\frac{2(n+1)L}{t|\Omega_{d_1}|}|\Omega_w|\overline M\mathbb E|S|.
\end{align*}
Since $C$ is nonempty,~\eqref{eq:first} gives $\mathbb E|S|>0$. Then we may divide by $\mathbb E|S|$ and combine the estimates to obtain
\begin{equation}\label{eq:combine}
    \begin{aligned}
        \frac{|C|}{q^n}=\frac{\mathbb E|S|}{|\Omega_w|}&\le2(1+\frac{1}{4t})\frac{1}{|\Omega_w|\overline M}\left(LM_0+\frac{2(n+1)L}{t|\Omega_{d_1}|}|\Omega_w|\overline M\right)\\
        &\le 2\left(1+\frac{1}{4t}\right)L\left(\frac{M_0}{|\Omega_w|\overline M}+\frac{2(n+1)}{t|\Omega_{d_1}|}\right)\\
        &= 2\left(1+\frac{1}{4t}\right)\frac{L}{|\Omega_{d_1}|}\left(1+\frac{2(n+1)}{t}\right),
    \end{aligned}
\end{equation}
where the last inequality follows by~\eqref{eq:M_0}. Since $t$ depends only on $q$ and $p$, the factor $2(1+\frac{1}{4t})(1+\frac{2(n+1)}{t})$ is $O_{q,p}(n)$. Moreover, since $d_1/n=p+\gamma/L+O(1/n)$ and $h_q'$ is bounded on $[p/2,p+t]$, applying~\eqref{eq:sphere} and substituting into~\eqref{eq:combine}, we obtain
\begin{equation}\label{eq:finite}
|C|\leq q^n 2\left(1+\frac{1}{4t}\right)\frac{L}{|\Omega_{d_1}|}\left(1+\frac{2(n+1)}{t}\right)\leq DLn^{3/2}q^{n(1-h_q(p+\gamma/L))},
\end{equation}
for a constant $D>0$ depending only on $q$ and $p$.

Finally, fix $\epsilon>0$ and let $c_0=h_q(p+\gamma)-h_q(p)>0$. Suppose that $R(C)\ge 1-h_q(p)-\epsilon$. Combining with~\eqref{eq:finite}, we have
$$1-h_q(p)-\epsilon\le 1-h_q(p+\gamma/L)+\frac{\log(DLn^{3/2})}{n}.$$
By the concavity of $h_q$, we have $h_q(p+\gamma/L)-h_q(p)\ge c_0/L$. It follows that $c_0/L\le\epsilon+\log(DLn^{3/2})/n$. If $L<c_0/(2\epsilon)$, then for all sufficiently large $n$ depending only on $q,p,\epsilon$, $\log(Dc_0n^{3/2}/(2\epsilon))/n\le\epsilon$. Consequently, $c_0/L\le 2\epsilon$, a contradiction. Hence $L\ge c_0/(2\epsilon)$, completing the proof with $c_{q,p}=c_0/2$.
\end{proof}

Moreover,~\eqref{eq:finite} gives a finite-length rate bound. Taking logarithms in~\eqref{eq:finite}, we obtain
$$R(C)\leq 1-h_q\left(p+\frac{\gamma}{L}\right)+\frac{\log_q(DLn^{3/2})}{n}.$$
Thus, there exists $n_0=n_0(q,p)$ such that this bound holds for every $n\geq n_0$, every positive integer $L$, and every $(p,L)$-average-radius list-decodable code $C\subseteq\Sigma^n$. The constants $D$, $\gamma$, and $n_0$ depend only on $q$ and $p$.

\section{Concluding remarks}

Guruswami and Vadhan~\cite{GV05} asked whether the lower bound $\Omega_{q,p}(1/\epsilon)$ holds for ordinary list-decodable codes. Theorem~\ref{thm:lower} establishes the corresponding lower bound for average-radius list-decodable codes. Guruswami et al.~\cite{GLM22} asked how the two list sizes compare for general families of codes. We use the stronger average-radius condition in~\eqref{eq:local}. Ordinary list-decoding bounds the number of codewords at distance at most $pn$ from $z$. Equation~\eqref{eq:local} bounds the number at distance at most $d_1$ when a codeword lies within distance $(p-\gamma)n$ of $z$. It remains open whether the lower bound for ordinary binary list-decodable codes can be improved from $\Omega_p(\log(1/\epsilon))$ to $\Omega_p((1/\epsilon)^\alpha)$ for some $\alpha>0$.

For list-recovery, fix $1\le\ell<q$ and $0<p<1-\ell/q$. An input is a tuple $\mathcal A=(A_1,\ldots,A_n)$ with $A_i\subseteq\Sigma$ and $|A_i|=\ell$ for each $i$. Define the distance to the input lists by $d(x,\mathcal A)=|\{i\in[n]:x_i\notin A_i\}|$. A code is $(p,\ell,L)$-average-radius list-recoverable if for every input $\mathcal A$ and every $L+1$ distinct codewords, their average distance to $\mathcal A$ is greater than $pn$. Write
$$h_{q,\ell}(p)=(1-p)\log_q\ell+p\log_q(q-\ell)-p\log_q p-(1-p)\log_q(1-p)$$
for the entropy function in the list-recovery capacity formula~\cite{GST24}. We conjecture that every code of rate at least $1-h_{q,\ell}(p)-\epsilon$ that is $(p,\ell,L)$-average-radius list-recoverable must have $L=\Omega_{q,\ell,p}(1/\epsilon)$ for sufficiently small fixed $\epsilon$ and all sufficiently large $n$.

If $d(x,\mathcal A)\le(p-\gamma)n$ for some $x\in C$, then at most $L$ codewords have distance at most $d_1$ from $\mathcal A$, including $x$. Otherwise, $x$ and $L$ other such codewords would have total distance at most $(p-\gamma)n+Ld_1\le(L+1)pn$, contradicting the average-radius condition. To extend Lemma~\ref{lem:intermediate}, one needs to choose input lists so that $\{y\in\Sigma^n:d(y,\mathcal A)=d_1\}$ has a large intersection with $\Omega_j(x)$ for each $j$ in the intermediate range.

For average-radius list-decodable codes, it remains to determine the optimal leading coefficient of $1/\epsilon$. More precisely, for fixed $q$ and $p$, does $\lim_{\epsilon\to 0}\epsilon\cdot L^{\mathrm{avg}}_{p,q}(\epsilon)$ exist, and if so, what is its value? For a prime power $q$, let $L^{\mathrm{avg,lin}}_{p,q}(\epsilon)$ denote the minimum positive integer $L$ such that every sufficiently large $n$ admits a linear $(p,L)$-average-radius list-decodable code over $\mathbb F_q$ of rate at least $1-h_q(p)-\epsilon$. Does the limit $\lim_{\epsilon\to 0}\epsilon\cdot L^{\mathrm{avg,lin}}_{p,q}(\epsilon)$ exist, and is it equal to the corresponding limit for arbitrary codes?

\section*{Acknowledgment}
During the preparation of this manuscript, the authors used OpenAI’s ChatGPT (GPT-6 Sol) as an auxiliary tool for exploratory mathematical discussions, checking calculations, and improving the exposition. After using this tool, the authors reviewed and edited the content and take full responsibility for the manuscript.

\end{document}